\documentclass[11pt,letterpaper]{article}
\usepackage[T1]{fontenc}
\usepackage{lmodern,microtype}
\usepackage[margin=1.03in,top=0.88in,bottom=0.87in]{geometry}
\usepackage{amsmath,amssymb,amsthm}
\usepackage{enumitem}
\usepackage{graphicx}
\usepackage{xcolor}
\usepackage{authblk}
\usepackage{hyperref}
\definecolor{inkblue}{HTML}{244C66}
\hypersetup{colorlinks=true,linkcolor=inkblue,citecolor=inkblue,urlcolor=inkblue,
  pdftitle={QuHash: A Hash-Based Incremental Set Commitment},
  pdfauthor={Ori Newman, Michael Sutton, and FreshAir08},
  pdfsubject={A dynamic set commitment with bounded updates and a full opening}}
\setlist[enumerate]{leftmargin=*,topsep=4pt,itemsep=2pt,parsep=0pt}
\newtheorem{theorem}{Theorem}
\newtheorem{lemma}{Lemma}
\newtheorem*{observation}{Observation}
\newcommand{\Link}{\mathsf{link}}
\newcommand{\Root}{\mathsf{root}}
\newcommand{\Decode}{\mathsf{decode}}
\newcommand{\QuHash}{QuHash}
\newcommand{\Nminus}{M}
\newcommand{\subhead}[1]{\par\smallskip\noindent\textbf{#1.}\enspace}
\title{QuHash: A Hash-Based Incremental Set Commitment}
\author[1,2]{Ori Newman}
\author[1]{Michael Sutton}
\author[1]{FreshAir08}

\affil[1]{Kaspa Research}
\affil[2]{Tel Aviv University, Tel Aviv, Israel}
\date{\today}

\begin{document}
\maketitle

\begin{abstract}
  We present \QuHash{}, an incremental set commitment based on a
  post-quantum collision-resistant hash function. \QuHash{} records insertions
  and deletions in an authenticated queue. Each deletion discards obsolete entries at the
  head and rotates surviving entries to the tail, inspecting at most six
  entries. We prove that the queue holds at most \(2n\) entries for a current
  set of size \(n\), even under repeated deletion and reinsertion.
  Each update takes a constant number of hash
  evaluations in the worst case. We apply the
  construction to cryptocurrency node synchronization.
\end{abstract}

\section{Introduction}
Consider a network in which several nodes keep copies of the same set of
records. An update inserts or deletes one record.
A new node can reconstruct the set by replaying every update, which can be
expensive even when the current set is small. To speed up synchronization,
the system can publish a short hash value, called a digest, for an
authenticated checkpoint. The new node can download a snapshot from an
untrusted peer, use the published digest to verify that the snapshot
contains exactly the records present at the checkpoint, and start
processing subsequent updates.

Bellare, Goldreich, and Goldwasser study incremental hashing of ordered
messages under block replacement~\cite[Sec.~3]{bgg94}. We study incremental
set commitments under insertions and deletions. Our snapshots contain
public data, so we require binding and leave hiding optional. A full
opening lets a verifier recover the current set and resume updates.

We will briefly review existing solutions to incremental set commitments:
a most simple approach is to maintain a balanced Merkle tree over the current set,
which allows for a logarithmic number of hash updates per insertion or deletion.
Opening entails providing the \(n\) leaves of the tree in proper order, and verification rebuilds the tree.
A merkle tree has the added advantage that it allows for logarithmic sized membership proofs~\cite[Sec.~4.1]{naor}.

Constant time updates are known and used, albeit with relatively strong cryptographic assumptions.
MuHash multiplies group elements and uses inverses for deletion, relying\footnote{Two sets with the same
  MuHash group product have equal sums of discrete logarithms modulo the
  group order. Knowing the logarithms still leaves the problem of finding
  two such sets~\cite[Sec.~4.3 and App.~C]{muhash}.}
on the quantum-vulnerable discrete logarithm assumption
in the random-oracle model~\cite{muhash,clarke}. LtHash~\cite[Sec.~6.3]{muhash} adds vectors, with
set collision resistance analyzed under the short integer solution
assumption in the random-oracle model~\cite[App.~A]{lewi}. Recent work lowered the
estimated collision cost for the published LtHash16
parameters~\cite{lthashattack}.

AdHash adds individual hashes modulo an integer~\cite[Sec.~5.1]{muhash}.
Its collision resistance relies on the hardness of random modular
weighted knapsack in the random-oracle model~\cite[Secs.~5.2--5.3]{muhash}.
The assumption is that finding two distinct subsets of random residues
with the same sum modulo that integer is hard for the chosen parameters.
Wagner's generalized birthday algorithm can find collisions faster than
generic birthday search for some AdHash parameters~\cite{wagner}.
For fixed parameters, the set versions of MuHash, LtHash, and AdHash give
digests that depend only on the current set. All three support updates
from net insertions and deletions and can combine the digests of disjoint
subsets.

The dynamic accumulator of Camenisch and Lysyanskaya supports short
membership witnesses under the also quantum-vulnerable strong RSA assumption~\cite{camenisch}.
For a fixed initial value, its accumulator value is independent of the
order of updates. It also supports net updates, using the trapdoor for
deletions. To combine two subsets by exponentiation, one needs the
product of one subset's representatives and the other subset's
accumulator value.

Our construction, \QuHash{}, foregoes short membership proofs or order
independence in favor of rapid updates with only weak assumptions.
It uses a constant number of hash evaluations
and dictionary operations per update. Its binding proof relies on
post-quantum collision resistance, which is also necessary for public,
succinct two-opening binding.\footnote{A perfectly correct noninteractive
commitment with public parameters and two-opening binding gives a
collision-resistant hash family whenever its digests are shorter than its
messages. Fix the committer's coins and use the digest as the hash output.
Given two colliding messages, compute each commitment again with those
coins and use the resulting private state to run the honest opening
algorithm for each message. Correctness guarantees that both openings verify
against the common digest.}
For a set of size \(n\), the retained
state and full opening use \(O(n)\) words. Producing an honest opening copies
\(O(n)\) words. Verifying it uses \(O(n)\) hash evaluations and dictionary
operations.

\QuHash{} records set updates in a hash-linked queue. Its two endpoint
hashes follow Devanbu and Stubblebine's design for authenticating FIFO
operations~\cite[Sec.~4]{devanbu}. As in segment cleaning in a
log-structured file system~\cite[Sec.~3.3]{lfs}, cleanup copies live
records forward so that obsolete entries can be discarded. Each
\QuHash{} deletion inspects at most six entries at the head. We prove
that this budget keeps the queue at most \(2n\) entries long.
A commitment to the endpoints and length lets a verifier authenticate
the retained queue and resume updates.

We provide a machine-checked formalization of our results in Lean~4.\footnote{The
  complete formalization is available at
  \url{https://github.com/kaspanet/research/tree/main/quhash/lean}.}

\section{Model and requirements}\label{sec:model}
Two edit histories reaching the same set may yield different digests.
Each digest binds the current set. An honest opening recovers the set and
the state needed to resume updates.

\subhead{Edit histories}
Fix a security parameter \(\lambda\). For \(x\in\{0,1\}^\lambda\), we write
\(+x\) for inserting \(x\) and \(-x\) for deleting \(x\). A history
\(\eta\) is a sequence of such edits. Write \(S_\eta\) for the resulting
set, with \(S_\varepsilon=\varnothing\) for the empty history. After
\(\eta\), the edit \(+x\) is legal exactly when \(x\notin S_\eta\), and
\(-x\) is legal exactly when \(x\in S_\eta\). A deleted element may be
reinserted. Write \(\eta u\) for the history obtained by appending edit
\(u\) to \(\eta\).

\subhead{Incremental set commitments}
Before the first edit, sample public parameters
\(pp\leftarrow\mathsf{Setup}(1^\lambda)\). We leave \(pp\) implicit below.
For fixed \(pp\), initialization and updates are public and deterministic.
Write \(\sigma_\eta\) for the updater's state after history \(\eta\) and
\(C_\eta\) for its public commitment. Initialization and each legal edit
\(u\) return both values.
\[
  (\sigma_\varepsilon,C_\varepsilon)=\mathsf{Init}(),\qquad
  (\sigma_{\eta u},C_{\eta u})=\mathsf{Update}(\sigma_\eta,u).
\]

\subhead{Correctness}
The updater generates a full opening
\(\pi_\eta=\mathsf{Open}(\sigma_\eta)\). Standard commitment
verification returns an acceptance bit~\cite[Sec.~8.12]{bonehshoup}.
Our verifier \(\mathsf{Verify}(C,\pi)\) returns the committed set
and updater state on acceptance, and \(\bot\) on rejection.
Our scheme in fact satisfies a stronger requirement described in Appendix~\ref{app:shared-continuation}: an honest opening of \(C_\eta\) lets
a joining party continue from a shared commitment:
for every legal history \(\eta\),
\(\mathsf{Verify}(C_\eta,\pi_\eta)=(S_\eta,\widehat{\sigma})\) for some
\(\widehat{\sigma}\). Starting from \(\widehat{\sigma}\) and from
\(\sigma_\eta\), the commitments must agree after every prefix of any
common legal continuation.

\subhead{Efficiency}
We seek a one-word digest and a constant worst-case number of fixed-size
hash evaluations and dictionary operations per update. For \(n=|S_\eta|\),
the updater's retained state and its full opening must each occupy
\(O(n)\) words of \(O(\lambda)\) bits. Producing an honest opening must copy
\(O(n)\) words. Verifying it and restoring the state must use \(O(n)\)
hash evaluations and dictionary operations.

\subhead{Computational binding}
A quantum polynomial-time (QPT) adversary \(\mathcal{A}\) receives
\(1^\lambda,pp\) and outputs \((C,\pi_0,\pi_1)\).
It wins if \(\mathsf{Verify}(C,\pi_i)=(S_i,\widehat{\sigma}_i)\) for both
\(i\in\{0,1\}\) and \(S_0\ne S_1\). We write
\(\operatorname{Adv}^{\rm bind}_{\mathsf{QuHash}}(\mathcal{A})\) for the
probability of this event over setup and the coins of \(\mathcal{A}\).
This probability must be negligible in \(\lambda\) for every QPT
adversary \(\mathcal{A}\).

\begin{theorem}[QuHash]\label{thm:main}
  Let \(H\) be a post-quantum collision-resistant hash family.
  Each \QuHash{} commitment consists of one hash output and is
  computationally binding.
  Each insertion or deletion requires \(O(1)\)
  fixed-size hash evaluations and \(O(1)\) dictionary operations in the
  worst case. For a current set of size \(n\), the updater retains \(O(n)\)
  words and the full opening consists of one hash value and at most \(2n\)
  events. Producing an honest opening copies \(O(n)\) words. Verifying it
  and restoring the state uses \(O(n)\) hash evaluations and dictionary
  operations. Restoring from an honest opening recovers
  the exact set and reproduces every future commitment on the same legal
  continuation.
\end{theorem}

\section{The hash queue}\label{sec:queue}
Setup of the scheme samples a public key for a post-quantum collision-resistant hash
family with \(\lambda\)-bit outputs. Write \(H\) for the selected hash
function.

\subhead{Authenticating the two ends}
We maintain an event queue, and the tail and head of a hash chain, authenticating a consecutive window of the event history.
An append to the queue extends the tail of the hash chain. A pop discards the oldest event in the queue and
moves the starting point (head) of the retained chain past that event.
We store the retained events in a FIFO queue \(Q\), its length \(L\), and
the endpoint hashes \(h,t\). Write \(\Vert\) for bit-string concatenation.
An event \(e\) consists of a one-bit sign followed by a \(\lambda\)-bit
element. When forming the root hash input, encode \(L\) as an unsigned
\((\lambda+3)\)-bit integer. The space bound below ensures that this width
suffices even immediately after an append.
\[
  \Link(s,e)=H(s\Vert e),\qquad
  \Root(h,L,t)=H(h\Vert L\Vert t).
\]
Throughout, each concatenation uses fields of specified widths, so its
field boundaries are unambiguous.

Initially \(Q\) is empty, \(L=0\), and \(h=t=p_0=H(\varepsilon)\), where
\(\varepsilon\) is the empty bit string. Appending \(e\) sets
\(t\gets\Link(t,e)\) and increments \(L\). Popping \(e\) from the head sets
\(h\gets\Link(h,e)\) and decrements \(L\).

\begin{figure}[ht]
  \centering
  \setlength{\unitlength}{1pt}
  \begin{picture}(330,108)
    \put(0,64){\makebox(87,22)[l]{Before the pop}}
    \put(104,64){\framebox(48,22){\(+a\)}}
    \put(152,64){\framebox(48,22){\(+b\)}}
    \put(200,64){\framebox(48,22){\(+c\)}}
    \put(248,64){\framebox(48,22){\(+d\)}}
    \put(104,99){\makebox(0,0){\(h=p_0\)}}
    \put(296,99){\makebox(0,0){\(t=p_4\)}}
    \put(104,93){\vector(0,-1){7}}
    \put(296,93){\vector(0,-1){7}}

    \put(0,9){\makebox(87,22)[l]{After the pop}}
    \put(152,9){\framebox(48,22){\(+b\)}}
    \put(200,9){\framebox(48,22){\(+c\)}}
    \put(248,9){\framebox(48,22){\(+d\)}}
    \put(152,44){\makebox(0,0){\(h=p_1\)}}
    \put(296,44){\makebox(0,0){\(t=p_4\)}}
    \put(152,38){\vector(0,-1){7}}
    \put(296,38){\vector(0,-1){7}}
  \end{picture}
  \caption{Each box is one retained queue event. Popping \(+a\) removes
    the first box and advances the head to \(p_1=\Link(p_0,+a)\).
    The tail stays at \(p_4\). From the new head, hashing \(+b,+c,+d\)
    in order still gives \(p_4\).}
  \label{fig:queue-endpoints}
\end{figure}
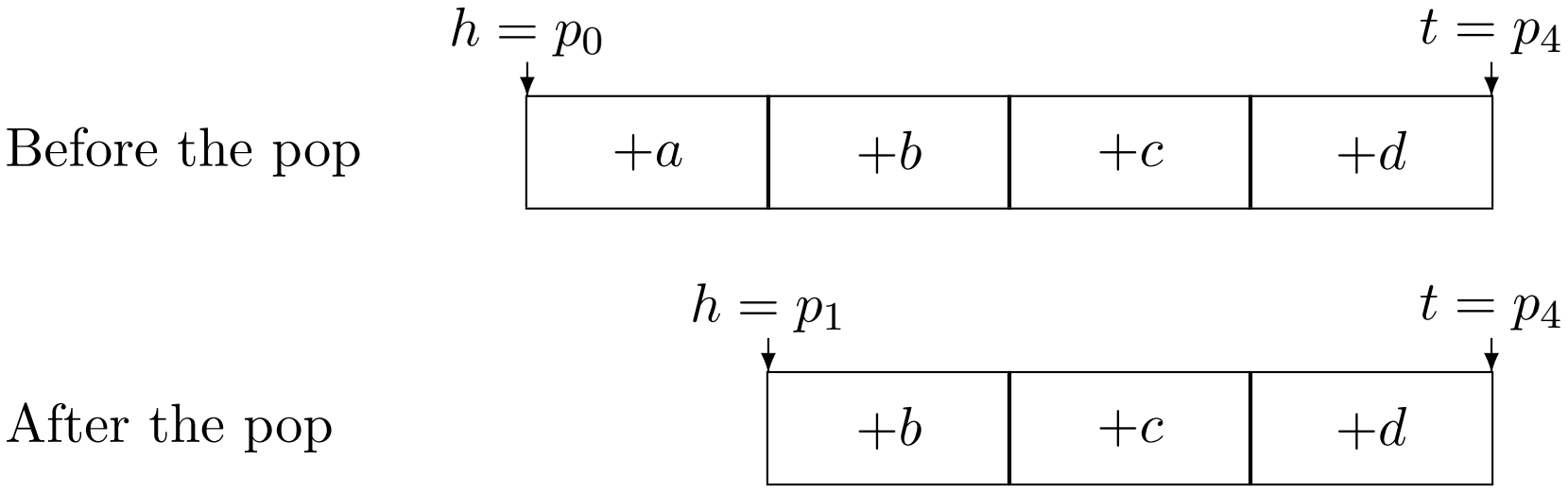

Thus \(h\) is the chain value immediately \emph{before} the first retained
event. Hashing the retained events in order from \(h\) recovers \(t\)
(Figure~\ref{fig:queue-endpoints}).

Initialization and each completed update return the state and its
commitment \(C=\Root(h,L,t)\).

\subhead{Update rule}
We additionally maintain a dictionary \(\Nminus[x]\) counting the minus events for \(x\)
currently in \(Q\). Appending a minus increments its count, and popping it from the queue
decrements the count. A missing key has count zero. Remove a key when its
count reaches zero.

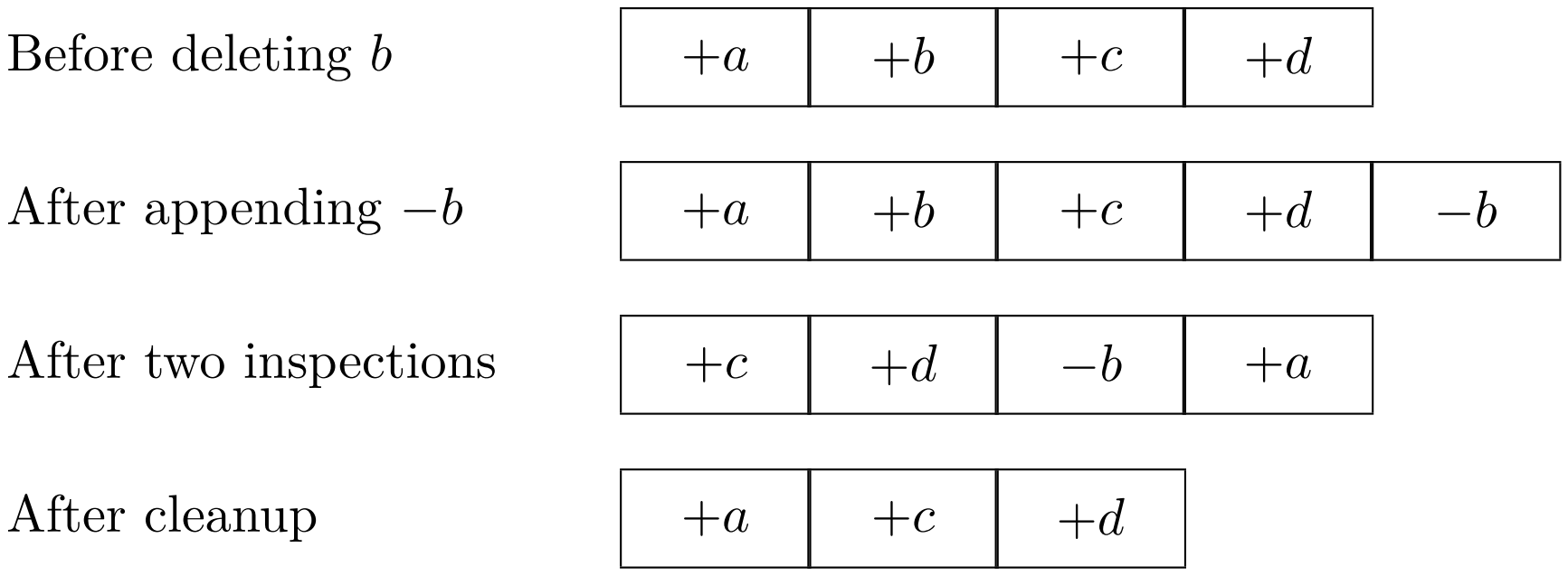
\begin{figure}[ht]
  \centering
  \setlength{\unitlength}{1pt}
  \begin{picture}(344,125)
    \put(0,101){\makebox(120,20)[l]{Before deleting \(b\)}}
    \put(128,101){\framebox(39,20){\(+a\)}}
    \put(167,101){\framebox(39,20){\(+b\)}}
    \put(206,101){\framebox(39,20){\(+c\)}}
    \put(245,101){\framebox(39,20){\(+d\)}}

    \put(0,69){\makebox(120,20)[l]{After appending \(-b\)}}
    \put(128,69){\framebox(39,20){\(+a\)}}
    \put(167,69){\framebox(39,20){\(+b\)}}
    \put(206,69){\framebox(39,20){\(+c\)}}
    \put(245,69){\framebox(39,20){\(+d\)}}
    \put(284,69){\framebox(39,20){\(-b\)}}

    \put(0,37){\makebox(120,20)[l]{After two inspections}}
    \put(128,37){\framebox(39,20){\(+c\)}}
    \put(167,37){\framebox(39,20){\(+d\)}}
    \put(206,37){\framebox(39,20){\(-b\)}}
    \put(245,37){\framebox(39,20){\(+a\)}}

    \put(0,5){\makebox(120,20)[l]{After cleanup}}
    \put(128,5){\framebox(39,20){\(+a\)}}
    \put(167,5){\framebox(39,20){\(+c\)}}
    \put(206,5){\framebox(39,20){\(+d\)}}
  \end{picture}
  \caption{Deleting \(b\) appends \(-b\) and sets the cleanup budget to
    five inspections. The first two rotate \(+a\) to the tail and discard
    \(+b\) because \(-b\) is still queued. Cleanup then proceeds to rotate \(+c\)
    and \(+d\) and discards \(-b\).}
  \label{fig:queue-deletion}
\end{figure}

Below we describe how the queue itself is maintained under insertions and deletions of elements:

\begin{enumerate}[midpenalty=10000]
  \item \textbf{Insert \(x\).} Append \(+x\) to the queue's tail.\footnote{A simpler variant
          could also run the same cleanup described in deletion after each insertion, at the cost of
          additional work per insertion.}
  \item \textbf{Delete \(x\).} Append \(-x\) to the queue's tail and set \(k=\min(6,L)\) once,
        using the length after the append. In each of \(k\) steps, pop one head
        event. If it is \(+y\) and \(\Nminus[y]=0\), append it at the tail.
        Otherwise discard it. Figure~\ref{fig:queue-deletion} shows a deletion.
\end{enumerate}

Six inspections keep the queue length at most \(2n\) for a set of size
\(n\) (Lemma~\ref{lem:space}). This is the smallest integer budget that
bounds the queue length in terms of \(n\) alone.\footnote{With five
  inspections, a singleton set can have an arbitrarily long queue. With
  six, the ratio \(L/n\) can approach two. Appendix~\ref{app:queue-analysis}
  gives the sharp bound for every integer budget.}

\subhead{Live and obsolete plus events}
A plus event \(+x\) is \emph{live} if no \(-x\) follows it in the current
queue, and \emph{obsolete} otherwise.

\par\smallskip\noindent\begin{minipage}{\linewidth}
  \textbf{Reinsertion.}\enspace
  Suppose the occurrences of \(x\) still in the queue are
  \[
    \underbrace{+x}_{\text{obsolete}}\ ,\qquad
    -x\ ,\qquad
    \underbrace{+x}_{\text{live}} .
  \]
  Other elements may occur between them. A test of current set membership
  would retain the first plus because \(x\) is live again. The intervening
  deletion identifies that first insertion as obsolete.
\end{minipage}\par

More generally, each element's signs alternate, and it is live exactly when
its last sign is plus. This holds for an empty queue. A legal update
appends the opposite sign if any signs for that element remain.
Popping a minus or a plus with a later minus preserves the decoded set.
A head plus with no later minus is the only remaining occurrence of that
element, so rotating it preserves the invariant. The first retained sign
of an element may be a minus.

\subhead{Generating and processing openings}
\(\mathsf{Open}\) returns \((h,Q)\), with the events in head-to-tail
order. Let \(\Decode(Q)\) contain the elements whose last sign is plus.
Given \(C\) and an opening, \(\mathsf{Verify}\) parses the opening and
rejects malformed fields, an unrepresentable length, or successive equal
signs in any element's subsequence. Starting with \(t=h\), the verifier
sets \(t\gets\Link(t,e)\) for each event \(e\) in head-to-tail order.
The same scan records each element's last sign. Set \(S=\Decode(Q)\) and
\(L=|Q|\). Check that
\[
  \Root(h,L,t)=C .
\]
On acceptance, \(\mathsf{Verify}\) returns \(S\) and the state consisting
of the queue, endpoints, length, and minus counts. It can count the
minus events in the same scan used to check the commitment.

\section{Analysis}\label{sec:bounds}
Call a deletion \emph{active} while its minus event remains in the queue.

\begin{observation}[Active deletions and queue length]
  Let \(n\) be the number of live elements and \(d\) the number of active
  deletions. Then the queue length satisfies \(L\leq n+2d\).
\end{observation}
\noindent
By the sign invariant, each of the \(n\) live elements contributes exactly
one live plus event. The \(d\) active deletions contribute \(d\) minus events.
In each element's alternating subsequence, every obsolete plus is
immediately followed by a distinct minus. Thus there are at most \(d\)
obsolete plus events.

\begin{lemma}[Queue length]\label{lem:space}
  Starting from the empty queue, after any sequence of legal updates the
  queue length \(L\) satisfies \(L\leq 2n\), where \(n\) is the current
  set size.\footnote{Appendix~\ref{app:budget-general} gives the coefficient
    for other cleanup budgets. Appendix~\ref{app:budget-average} bounds the
    time-average length when honest deletions select uniformly.}
\end{lemma}
\begin{proof}
  We use strong induction on the number of updates. The empty queue satisfies
  the bound. Let \(d\) be the current number of active deletions. By the
  observation above, it suffices to show \(2d\leq n\), which holds if \(d=0\).

  For \(d>0\), take the first minus from the head of the current queue.
  Write \(L'\) and \(n'\) for the queue length and set size just
  before appending this minus. Every later minus is still behind it, so
  exactly \(d\) deletions have occurred since then. Two bounds follow.
  \begin{itemize}[nosep]
    \item \(6d\leq L'\). Each deletion either scans six entries ahead of
      the minus or reaches and discards it. Only the original \(L'\) entries
      could be scanned ahead of it, each at most once, since all appends
      and rotations go to the tail. If \(L'<6d\), the minus would have
      been discarded.
    \item \(n\geq n'-d\). Starting from \(n'\) live elements, the \(d\)
      deletions removed one each, and any insertions increased the set size.
  \end{itemize}
  Combining these bounds with the induction hypothesis \(L'\leq 2n'\) gives
  \[
    6d\leq L'\leq 2n'\leq 2(n+d).
  \]
  Rearranging gives \(2d\leq n\), as required.
\end{proof}

\begin{proof}[Proof of Theorem~\ref{thm:main}]
  \emph{Correctness and continuation (Appendix~\ref{app:shared-continuation}).}
  By the sign invariant in Section~\ref{sec:queue}, an honest queue decodes to
  the current set. The endpoint invariant ensures that the reconstructed
  tail and the queue length reproduce the commitment. State restoration
  recovers the updater's exact queue and endpoints. Since the minus counts are determined by the
  queue, the deterministic update rule produces the same commitments on
  every legal continuation.

  \emph{Binding.} Section~\ref{sec:security} reduces computational
  binding to post-quantum collision resistance of \(H\).

  \emph{Costs.} An insertion appends one event. A deletion appends one event
  and pops at most six, each with at most one further append. Each endpoint
  operation takes one link hash and a constant number of dictionary operations.
  Returning the commitment takes one root hash. The minus-count index has at
  most \(L\) keys and every count is at most \(L\). With a linear-space
  dictionary, the queue, index, and optional live-set dictionary occupy
  \(O(L)\) words of \(O(\lambda)\) bits. Producing an opening copies \(L\)
  events and one hash. Verification with state restoration uses \(L\) link
  hashes, one root hash, and \(O(L)\) dictionary operations. The queue
  length bound gives the claimed bounds for the current \(n\).
\end{proof}

\subhead{Exact update costs}
A deletion inspecting \(k\) entries and retaining \(r\) uses
\(1+k+r\leq 13\) link hashes. Storing the chain value after each entry
costs one extra word per entry and lets a pop advance the head by reading
that value. The count then falls to \(1+r\leq 7\). Both bounds are attained
by inserting seven distinct elements and deleting the seventh. Each update
also evaluates one root hash to return the commitment.
Dictionary running time depends on the implementation.

\section{Reduction to collision resistance}\label{sec:security}
\subhead{Extracting a collision}
Given two distinct openings \((h_0,Q_0)\) and \((h_1,Q_1)\) that both
verify against the same commitment \(C\), the following algorithm finds
a collision in \(H\). For each \(i\in\{0,1\}\), compute the chain from
\(h_i\) through \(Q_i\), retaining the intermediate hashes. Let
\(L_i=|Q_i|\) and \(t_i\) be the resulting tail.

\paragraph{Equal lengths.}
Suppose \(L_0=L_1\). If either endpoint differs, the two root inputs
\(h_i\Vert L_i\Vert t_i\) are distinct and both hash to \(C\), giving a
collision. Otherwise the endpoints agree. Starting from the common
tail, compare the links backwards. At each step the link outputs agree.
If their inputs differ, they give a collision. If the inputs agree, the
fixed field widths give the same event and preceding hash, so the scan
can continue. The chains have the same length, so if every link agrees,
the openings are identical, contrary to the premise.

\paragraph{Different lengths.}
Consider a chain starting at \(h\). Prepending a nonempty cycle from
\(h\) back to \(h\) would make the chain longer while preserving both
endpoints. The backward scan would match every link of the original
chain and stop before comparing any link in the cycle. Collision
resistance alone cannot rule this out. For instance, a single link
\(\Link(h,e)=h\) forms a cycle without exhibiting two distinct hash
inputs with the same output. Including the length in the root input
distinguishes the two chains. Whenever \(L_0\ne L_1\), the inputs
\(h_0\Vert L_0\Vert t_0\) and \(h_1\Vert L_1\Vert t_1\) are distinct.
Since both hash to \(C\), they give a collision.

\subhead{Computational binding}
Given a public challenge key \(k\) for \(H\), the collision finder
\(\mathcal{B}\) sets the QuHash public parameters to use \(H_k\) and runs
\(\mathcal{A}\) on \(1^\lambda\) and those parameters. This gives
\(\mathcal{A}\) the same setup distribution as in the binding game.
The finder parses the two opening frames and applies the extraction
above whenever both parse. If \(\mathcal{A}\) wins, its two accepted
openings of the same commitment give different sets, hence distinct
pairs \((h,Q)\), and the finder outputs a collision. Thus
\[
  \operatorname{Adv}^{\rm bind}_{\mathsf{QuHash}}(\mathcal{A})
  \leq \operatorname{Adv}^{\rm coll}_H(\mathcal{B}).
\]
The finder runs \(\mathcal{A}\) once. Parsing is linear in the frame
lengths, and extraction processes \(O(L_0+L_1)\) links. The adversary
must output the opening frames explicitly, so if \(\mathcal{A}\) is QPT
their total length is polynomial in \(\lambda\).
Each link takes polynomial time to process, so the finder is also QPT.
Post-quantum collision resistance therefore makes the binding advantage
negligible.

\subhead{Resuming after verification}
An attacker might try to supply an accepted opening of an honestly
generated commitment that causes a verifier to diverge on later legal
updates. This is the adversarial counterpart to the honest-opening
requirement in Appendix~\ref{app:shared-continuation}. Any distinct
accepted opening yields a collision when paired with the honest opening,
even if both openings recover the same set. By correctness, resuming
from the state recovered by an honest opening gives the same commitment
after every subsequent legal edit.

\subhead{Generic collision bounds}
For an ideal hash with \(\lambda\)-bit outputs, the probability of a
collision among \(q\) distinct classical queries is at most
\(\binom{q}{2}/2^\lambda\), counting verification queries. Generic
collision finding with constant success takes order \(2^{\lambda/2}\)
classical queries or \(2^{\lambda/3}\) quantum queries~\cite{zhandry}.
For a 384-bit output, these bounds correspond to approximately \(2^{192}\)
classical or \(2^{128}\) quantum queries.

\section{Applications}

\subsection{Cryptocurrency node synchronization}
A cryptocurrency node can verify new spends using a snapshot of the ledger's
unspent transaction outputs (UTXOs) at a checkpoint.
Wuille~\cite{wuille} proposed using MuHash to maintain a rolling hash of
Bitcoin's UTXO set. The Bitcoin Cash fast-sync proposal checks a downloaded
snapshot against a digest bundled with the node software~\cite{bch}.
Kaspa checks a snapshot against a commitment in the corresponding block
header.
Utreexo supports membership proofs for individual outputs being
spent~\cite{utreexo}. We consider verification of the full snapshot.

\subhead{Consensus ordering}
Initialize the queue at an agreed checkpoint with one insertion per live record
in a prescribed order. Consensus must also fix the order of subsequent updates.
For example, each block may apply its validated net removals in outpoint order,
followed by its net additions in outpoint order. Replaying intermediate
transaction events can yield a different queue. Once the protocol fixes the
initial state and the order, every node derives the same queue.

\subhead{Snapshot transfer}
For a UTXO with canonical serialization \(u\), including its outpoint,
use \(x=H(u)\) as its queue element. A peer sends
the queue opening and one full record per live digest. The joining node
verifies the queue against the authenticated checkpoint commitment,
hashes the supplied records, and requires exactly one match for each live
digest, no extra records, and distinct live outpoints. It can then build
the UTXO database and resume from the restored queue. Opening the same
queue to different records for
one live digest gives a record-hash collision. The download contains the
live payload plus \(O(n)\) fixed-width words.

A joining node can identify the live records by scanning \(Q\) from tail
to head. Starting with an empty \(\Nminus\), it increments \(\Nminus[x]\)
at each \(-x\). At \(+x\), the count is zero exactly when no later deletion
of \(x\) occurs, so only then is the full record required. At the end of
the scan, \(\Nminus\) is the minus-count index needed to resume updates.

If the protocol guarantees that each outpoint can be created only once, a
node can eliminate the separate minus-count index by consulting the UTXO
set during cleanup. Store the outpoint with each insertion and apply the
current spend to the UTXO set before cleanup begins. When cleanup reaches
a plus event, rotate it to the tail if its outpoint is still present and
discard it otherwise. A spent outpoint stays absent, so this lookup
suffices. Cleanup discards minus events as it reaches them. On restoration,
the verified live records supply the outpoints for live plus events, and
the remaining plus events can be marked obsolete.

\subsection{Secure update propagation}
A service that changes its runtime configuration must distribute those
changes to the machines that use it. As an example, in Facebook, subscribers could
forward configuration updates to one another, reducing the load on the
central distributor~\cite{facebooklad}. A subscriber catching up after
being offline may receive many edits from a peer.

Forwarding a signature for each individual update is possible,
but the network and verification costs add up when a subscriber catches up on many missed updates.
Facebook alleviates this, by maintaining an incremental commitment to the current configuration,
and signing the digest and version number, so a subscriber can verify a
batch using one signature~\cite[Secs.~3.2--3.3]{lewi}.

The incremental commitment used by Facebook was LtHash16~\cite[Sec.~1.2]{lewi}.
We suggest  that \QuHash{}  can be used for the same purpose, with weaker assumptions.
We believe performance-wise, \QuHash{} should be similar to LtHash.

The main tradeoff is that \QuHash{} uses more storage, but only linearly so in the size of the current configuration itself.
A second disadvantage is that LtHash is more flexible: branching updates are possible,
and so long as they reach the same resulting configuration, the path can be forgotten~\cite[Sec.~3.2]{lewi}.
The published protocol models a single sequence of updates~\cite[Sec.~3.2]{lewi},
but we remark that using \QuHash{} with branching updates would warrant some more bookkeeping.

\begingroup
\small
\bibliographystyle{abbrv}
\bibliography{references}

@misc{bonehshoup,
  author       = {Dan Boneh and Victor Shoup},
  title        = {\href{https://crypto.stanford.edu/~dabo/cryptobook/BonehShoup_0_6.pdf}{A Graduate Course in Applied Cryptography}},
  howpublished = {Version 0.6},
  year         = {2023}
}

@inproceedings{zhandrycollapsing,
  author       = {Mark Zhandry},
  title        = {\href{https://crypto.iacr.org/2022/papers/538805_1_En_20_Chapter_OnlinePDF.pdf}{New Constructions of Collapsing Hashes}},
  booktitle    = {CRYPTO},
  year         = {2022}
}

@inproceedings{bgg94,
  author    = {Mihir Bellare and Oded Goldreich and Shafi Goldwasser},
  title     = {\href{https://cseweb.ucsd.edu/~mihir/papers/inc1.pdf}{Incremental cryptography: the case of hashing and signing}},
  booktitle = {CRYPTO},
  pages     = {216--233},
  year      = {1994}
}

@inproceedings{catalanofiore,
  author    = {Dario Catalano and Dario Fiore},
  title     = {\href{https://eprint.iacr.org/2011/495}{Vector commitments and their applications}},
  booktitle = {PKC},
  pages     = {55--72},
  year      = {2013}
}

@inproceedings{muhash,
  author    = {Mihir Bellare and Daniele Micciancio},
  title     = {\href{https://cseweb.ucsd.edu/~mihir/papers/inc-hash.pdf}{A new paradigm for collision-free hashing: incrementality at reduced cost}},
  booktitle = {EUROCRYPT},
  pages     = {163--192},
  year      = {1997}
}

@inproceedings{camenisch,
  author    = {Jan Camenisch and Anna Lysyanskaya},
  title     = {\href{https://doi.org/10.1007/3-540-45708-9_5}{Dynamic accumulators and application to efficient revocation of anonymous credentials}},
  booktitle = {CRYPTO},
  pages     = {61--76},
  year      = {2002}
}

@inproceedings{clarke,
  author    = {Dwaine Clarke and Srinivas Devadas and Marten van Dijk and Blaise Gassend and G. Edward Suh},
  title     = {\href{https://www.csl.cornell.edu/~suh/papers/asiacrypt03.pdf}{Incremental multiset hash functions and their application to memory integrity checking}},
  booktitle = {ASIACRYPT},
  pages     = {188--207},
  year      = {2003}
}

@inproceedings{devanbu,
  author    = {Premkumar T. Devanbu and Stuart G. Stubblebine},
  title     = {\href{https://web.cs.ucdavis.edu/~devanbu/files/oak98.pdf}{Stack and queue integrity on hostile platforms}},
  booktitle = {IEEE Symposium on Security and Privacy},
  year      = {1998}
}

@misc{utreexo,
  author = {Thaddeus Dryja},
  title  = {\href{https://eprint.iacr.org/2019/611}{Utreexo: a dynamic hash-based accumulator optimized for the Bitcoin UTXO set}},
  howpublished = {Cryptology ePrint Archive, Report 2019/611},
  year   = {2019}
}

@misc{bch,
  author = {Josh Green},
  title  = {\href{https://bitcoincashresearch.org/t/chip-2021-07-utxo-fastsync/502}{UTXO Fastsync}},
  howpublished = {Bitcoin Cash Improvement Proposal 2021-07, draft},
  year   = {2021}
}

@misc{facebooklad,
  author       = {{Facebook Engineering}},
  title        = {\href{https://engineering.fb.com/2018/07/19/data-infrastructure/location-aware-distribution-configuring-servers-at-scale/}{Location-Aware Distribution: Configuring Servers at Scale}},
  year         = {2018}
}

@misc{lewi,
  author = {Kevin Lewi and Wonho Kim and Ilya Maykov and Stephen Weis},
  title  = {\href{https://eprint.iacr.org/2019/227}{Securing update propagation with homomorphic hashing}},
  howpublished = {Cryptology ePrint Archive, Report 2019/227},
  year   = {2019}
}

@misc{lthashattack,
  author       = {Rui Ding and Xiaorui Gong and Hao Jiang and Lili Tang},
  title        = {\href{https://eprint.iacr.org/2026/2083}{Two-bit lifting for ternary {SIS}: polynomial-time collision attacks on {LtHash}}},
  howpublished = {Cryptology ePrint Archive, Paper 2026/2083},
  year         = {2026}
}

@inproceedings{wagner,
  author    = {David Wagner},
  title     = {\href{https://people.eecs.berkeley.edu/~daw/papers/genbday.html}{A Generalized Birthday Problem}},
  booktitle = {CRYPTO},
  pages     = {288--304},
  year      = {2002}
}

@inproceedings{naor,
  author    = {Moni Naor and Kobbi Nissim},
  title     = {\href{https://www.usenix.org/conference/7th-usenix-security-symposium/certificate-revocation-and-certificate-update}{Certificate revocation and certificate update}},
  booktitle = {7th USENIX Security Symposium},
  year      = {1998}
}

@article{lfs,
  author  = {Mendel Rosenblum and John K. Ousterhout},
  title   = {\href{https://www.cs.cmu.edu/~15712/papers/rosenblum92.pdf}{The design and implementation of a log-structured file system}},
  journal = {ACM Transactions on Computer Systems},
  volume  = {10},
  number  = {1},
  pages   = {26--52},
  year    = {1992}
}

@misc{wuille,
  author = {Pieter Wuille},
  title  = {\href{https://mirror.b10c.me/lists/bitcoindev/CAPg\%2BsBgruEiXya6oFy6VpmR1KPDebjeGDtZZU\%2BfacZx5\%3DL_a5w\%40mail.gmail.com/}{Rolling UTXO set hashes}},
  howpublished = {Bitcoin development mailing list},
  month  = {15 May},
  year   = {2017}
}

@article{zhandry,
  author  = {Mark Zhandry},
  title   = {\href{https://www.rintonpress.com/xxqic15/qic-15-78/0557-0567.pdf}{A note on the quantum collision and set equality problems}},
  journal = {Quantum Information and Computation},
  volume  = {15},
  number  = {7--8},
  pages   = {557--567},
  year    = {2015}
}
\endgroup

\appendix
\section{Cryptographic definitions}\label{app:crypto-definitions}

Let \(\lambda\) be the security parameter. A function
\(\epsilon\colon\mathbb{N}\to[0,1]\) is negligible if, for every positive
polynomial \(p\), there is a \(\lambda_0\) such that
\(\epsilon(\lambda)<1/p(\lambda)\) for all
\(\lambda\geq\lambda_0\)~\cite[Sec.~2.3]{bonehshoup}.
A quantum polynomial-time (QPT) adversary is a uniform quantum
algorithm that runs in time polynomial in \(\lambda\)~\cite[Sec.~2]{zhandrycollapsing}.

\subsection{Incremental set commitments}\label{app:incremental}
In standard commitment schemes, the deterministic verification algorithm
takes a commitment, a claimed message, and opening information, and
returns an acceptance bit~\cite[Sec.~8.12]{bonehshoup}.
Updatable vector commitments add update algorithms and require honest
openings to verify after a sequence of updates~\cite[Sec.~3]{catalanofiore}.

An edit inserts an absent element or deletes a present element. A history
\(\eta\) is legal if each edit is legal for the set produced by its
predecessors, starting from \(S_\varepsilon=\varnothing\). Write \(S_\eta\)
for the resulting set and \(\eta u\) for appending a legal edit \(u\).
Sample public parameters \(pp\leftarrow\mathsf{Setup}(1^\lambda)\).
Given \(pp\), write \(\sigma_\eta\) for the maintained state, \(C_\eta\)
for its commitment, and \(\pi_\eta\) for an honest opening. The algorithms
satisfy
\[
  \begin{aligned}
    (\sigma_\varepsilon,C_\varepsilon) & = \mathsf{Init}(pp),                      &
    (\sigma_{\eta u},C_{\eta u})       & = \mathsf{Update}(pp,\sigma_\eta,u),        \\
    \pi_\eta                           & \leftarrow \mathsf{Open}(pp,\sigma_\eta), &
    b                                  & = \mathsf{Verify}(pp,C,\pi)\in\{0,1\}.
  \end{aligned}
\]
Initialization, updates, and verification are deterministic. A well-formed
full opening \(\pi\) determines a set \(S(\pi)\). The verifier returns
\(b=1\) on acceptance and \(b=0\) on rejection.

\subhead{Perfect correctness after updates}
For every generated \(pp\), every legal history \(\eta\), and every
honestly generated opening \(\pi_\eta\),
\[
  S(\pi_\eta)=S_\eta
  \qquad\text{and}\qquad
  \mathsf{Verify}(pp,C_\eta,\pi_\eta)=1.
\]
Commitments are indexed by histories. Two histories that reach the
same set may yield different commitments.

\subhead{Computational binding}
We adapt the two-opening binding experiment to full sets~\cite[Sec.~8.12]{bonehshoup}.
Sample \(pp\leftarrow\mathsf{Setup}(1^\lambda)\) and let
\(\mathcal{A}(1^\lambda,pp)\) output \(C,\pi_0,\pi_1\). It wins if
\[
  \mathsf{Verify}(pp,C,\pi_i)=1 \text{ for } i\in\{0,1\}
  \qquad\text{and}\qquad
  S(\pi_0)\ne S(\pi_1).
\]
Computational binding requires negligible win probability in \(\lambda\)
for every QPT adversary.

Hiding requires commitments to two messages chosen by the adversary to
be computationally indistinguishable~\cite[Sec.~8.12]{bonehshoup}.
QuHash authenticates public snapshots, so the model requires binding.

\subsection{Continuing a shared commitment}\label{app:shared-continuation}
When several parties maintain a shared commitment, a party that joins
later needs a state from which it can apply subsequent edits.
Rebuilding from the set can produce a different commitment.

We therefore extend \(\mathsf{Verify}(pp,C,\pi)\) to return
\((S(\pi),\widehat{\sigma})\) on acceptance and \(\bot\) on rejection.
A successful result lets the receiving party continue from
\((C,\widehat{\sigma})\). For an honest opening of \(C_\eta\),
updating from \(\widehat{\sigma}\) along any legal
continuation must succeed and produce the same commitment after each
edit as updating from \(\sigma_\eta\).
The correctness proof of Theorem~\ref{thm:main} establishes this
requirement for QuHash.

\subsection{Collision-resistant hash families}\label{app:collision-resistance}
A hash family \(H\) consists of a probabilistic polynomial-time key
generator \(\mathsf{Gen}\) and a deterministic polynomial-time
evaluator~\cite[Sec.~8.1]{bonehshoup}. For each \(\lambda\) and key
\(k\) in the support of \(\mathsf{Gen}(1^\lambda)\), write
\(H_k\colon\mathcal{X}_\lambda\to\{0,1\}^{\ell(\lambda)}\) for the
resulting function, where \(\mathcal{X}_\lambda\) is an efficiently
recognizable input domain and \(\ell(\lambda)\) is the output length.

\subhead{Collision game \(\mathsf{Coll}_{H,\mathcal{B}}(1^\lambda)\)}
\begin{enumerate}[nosep]
  \item The challenger samples a public hash key
        \(k\leftarrow\mathsf{Gen}(1^\lambda)\) and gives \(1^\lambda\)
        and \(k\) to \(\mathcal{B}\).
  \item The adversary \(\mathcal{B}\) outputs two strings \(x_0,x_1\).
  \item The game returns \(1\) if
        \(x_0,x_1\in\mathcal{X}_\lambda\), \(x_0\ne x_1\), and
        \(H_k(x_0)=H_k(x_1)\). Otherwise it returns \(0\).
\end{enumerate}

\subhead{Post-quantum collision resistance}
The family \(H\) is post-quantum collision resistant if, for every QPT
adversary \(\mathcal{B}\), the probability that \(\mathcal{B}\) wins,
\[
  \operatorname{Adv}^{\rm coll}_{H}(\mathcal{B};\lambda)
  :=\Pr\!\left[\mathsf{Coll}_{H,\mathcal{B}}(1^\lambda)=1\right],
\]
is negligible in \(\lambda\)~\cite[Def.~1]{zhandrycollapsing}.

\section{The sharp tradeoff between head inspections and queue length}\label{app:queue-analysis}

With six inspections per deletion, Lemma~\ref{lem:space} bounds the
queue length \(L\) by twice the current set size \(n\). We show
that both constants are sharp. With five inspections, the queue can be
arbitrarily long even when only one element remains. With six, the
supremum of \(L/n\) over histories ending in a nonempty set is exactly
two. We determine this supremum for every integer budget \(k\geq 6\).
A seventh inspection lowers the worst-case bound from \(2n\) to about
\(1.59n\). However, under the practical assumptions of a fixed set size
and uniformly random deletions, the six-inspection rule already gives
an expected average queue length of at most \(1.375n\). We also bound the average when an
adversary chooses some of the deletions.

\subsection{The space bound for every integer budget}\label{app:budget-general}

Replace six by a fixed positive integer \(k\) in the cleanup rule.
After appending a minus, inspect the
first \(k\) entries, or the entire queue if it is shorter. Insertions
still append one event. Start from the empty queue and allow the key
universe to grow with the history. We prove the upper bound here.
Section~\ref{app:budget-sharpness} constructs the histories that show
why it is sharp and why five inspections fail.

\begin{theorem}[Sharp cleanup threshold]\label{thm:budget}
  For the fixed-budget FIFO rule, the following bounds hold.
  \begin{enumerate}
    \item If \(1\leq k\leq5\), then for every \(M\) some legal history
      ends with \(n=1\) and \(L>M\).
    \item If \(k\geq6\), every legal history satisfies
      \[
        L\leq c_k n,\qquad c_k=\frac{k-1-\sqrt{(k-3)^2-8}}{2}.
      \]
      For every \(\varepsilon>0\), legal histories with arbitrarily large
      \(n\) attain \(L>(c_k-\varepsilon)n\).
  \end{enumerate}
\end{theorem}
\begin{proof}[Proof of the upper bound]
  Repeat the induction in Lemma~\ref{lem:space}, with \(c\) in place of
  two. If there are no active deletions then \(L=n\). Otherwise, let \(d\)
  be their number and let \(L',n'\) refer to the state just before the
  first surviving minus was appended. Its survival gives
  \[
     kd\leq L'\leq c n'\leq c(n+d),
     \qquad\text{so}\qquad (k-c)d\leq cn.
  \]
  Since \(L\leq n+2d\), the induction closes if
  \(1+2c/(k-c)\leq c\). Equality gives
  \(c^2-(k-1)c+k=0\). For \(k\geq6\) the smaller root is \(c_k\) and
  satisfies \(1<c_k<k\).
\end{proof}

\begin{figure}[htbp]
  \centering
  \includegraphics[width=0.76\linewidth]{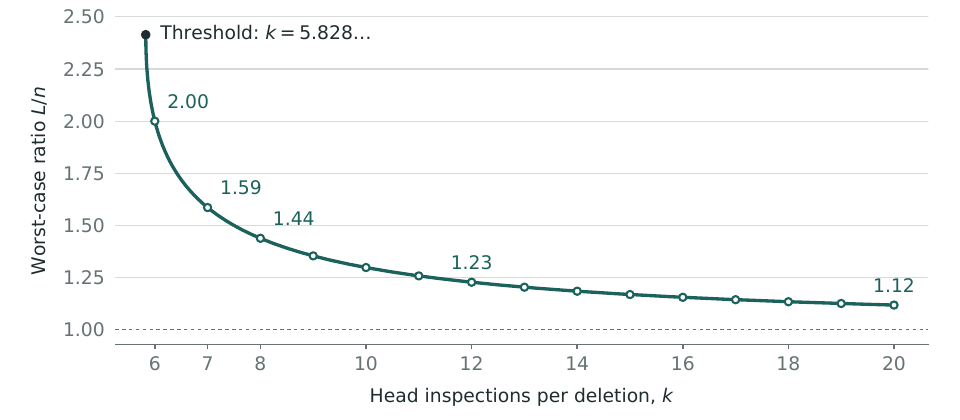}
  \caption{The curve traces the coefficient \(c_k\) from
    Theorem~\ref{thm:budget}, starting at \(k=3+2\sqrt{2}\).
    Open circles mark integer budgets. At each such budget, \(c_k\) is
    the sharp worst-case ratio \(L/n\).}
  \label{fig:cleanup-budget}
\end{figure}

The seventh inspection lowers the worst-case ratio from \(2\) to about
\(1.586\). The eighth brings it down to about \(1.438\)
(Figure~\ref{fig:cleanup-budget}). As \(k\) grows, \(c_k=1+2/k+O(k^{-2})\).%
\footnote{A rational budget \(b\geq 3+2\sqrt2\) can be implemented by
  assigning deletion \(i\) exactly \(\lfloor ib\rfloor-\lfloor(i-1)b\rfloor\)
  inspections, capped at the queue length. Over \(d\) consecutive deletions
  the assigned total exceeds \(bd-1\). A surviving minus therefore gives
  \(bd-1<L'\). The same induction gives \(L\leq c_b n+C\), where \(c_b\)
  is the displayed root with \(k=b\). Taking \(C\geq 2/(b-c_b-2)\)
  absorbs the rounding. For \(b=u/v\) in lowest terms, the commitment
  must also bind the deletion count modulo \(v\) to resume the schedule.}

\subsection{Histories that force the bound}\label{app:budget-sharpness}

One deletion strategy gives both lower bounds. Choose elements for
deletion \emph{after} their live pluses have rotated to the tail.
Each rotated plus and its new minus then lie behind the part of the
queue being scanned. If every
original live entry rotates during a pass over \(L\) entries, the pass
takes about \(L/k\) deletions. The next queue then has about \(n+L/k\)
entries for \(n-L/k\) live elements. This suggests that one pass sends
the ratio \(r=L/n\) to
\[
   F_k(r)=\frac{k+r}{k-r}.
\]
Its fixed points solve the same quadratic that gives the upper bound.
The following construction realizes the map in the limit using distinct
keys for every insertion, even when some groups of \(k\) head entries
contain no live entry to spend.

\begin{lemma}\label{lem:queue-passes}
  Start with \(r_0=1\) and set \(r_{j+1}=F_k(r_j)\) while \(r_j<k\).
  For any fixed number of such passes, there are legal histories with
  final \(n\) arbitrarily large and \(L/n\) arbitrarily close to \(r_j\).
\end{lemma}
\begin{proof}
  Describe a queue by its pattern of live and obsolete entries. Start
  with many copies of the one-entry live pattern. Suppose the current
  queue consists of copies of a pattern of length \(w\) with \(a\) live
  entries, where \(w<ka\). Fix a positive integer \(B\).
  Divide the queue into groups of \(B\) batches, each batch containing
  \(k\) copies of the pattern. Scanning a batch takes \(w\) deletions and
  rotates all \(ka\) live entries if none is spent before its inspection.

  At the start of each group, insert \(w\) fresh elements and use these
  for the first batch's deletions. In each subsequent batch, delete the
  first \(w\) live entries rotated by the preceding batch. All chosen
  elements are live, and their entries are already behind the batch being
  scanned. Each group therefore emits the same pattern. Its length and
  live count are, respectively,
  \[
    w'=w+B(w+ka),\qquad a'=w+B(ka-w).
  \]
  Indeed, the tail receives \(w\) fresh pluses, \(Bw\) minuses and \(Bka\)
  rotations. The fresh elements are spent, as are \(w\) of the rotations
  from each batch except the last. The original queue has now been
  fully scanned, leaving only the new repeated pattern.

  With \(r=w/a\), the exact new ratio is
  \[
    \frac{w'}{a'}=
    \frac{k+(1+1/B)r}{k-(1-1/B)r}
    \ \longrightarrow\ F_k(r) \quad (B\to\infty).
  \]
  For \(j\) passes start with a multiple of \((kB)^j\) entries, so every
  group is complete. For fixed \(j\), continuity gives convergence at
  each of the \(j\) steps, and each strict inequality \(r_i<k\) needed
  to take the next step holds for all sufficiently large \(B\).
  Increasing the initial multiple scales the final population.
\end{proof}

\subhead{Five inspections}
A deletion appends one minus and pops at most five entries, so it can
shorten the queue by at most four. This is why we drive \(L/n\) above
four before deleting down to one element. For \(k=5\), six iterations
starting at \(1\) give
\[
  1,\quad \frac32,\quad \frac{13}{7},\quad \frac{24}{11},
  \quad \frac{79}{31},\quad \frac{117}{38},\quad \frac{307}{73}>4.
\]
Thus one can reach \(L>(4+\varepsilon)n\) for arbitrarily large \(n\)
and a fixed \(\varepsilon>0\). After \(n-1\) further deletions the queue
has length at least
\(L-4(n-1)>\varepsilon n+4\), with just one element left.
For \(2\leq k<5\), on \([1,k-1]\) the function
\(F_k\) exceeds its argument and has no fixed point, so its iterates
eventually exceed \(k-1\). With \(k=1\) a deletion never shortens the queue.

\subhead{Six or more inspections}
For \(k\geq6\), \(F_k\) is increasing below \(c_k\), fixes \(c_k\), and
satisfies \(F_k(r)>r\) for \(1\leq r<c_k\). The iterates from \(1\)
therefore increase to \(c_k\), the first fixed point. By
Lemma~\ref{lem:queue-passes}, no smaller leading coefficient can bound
\(L\), even with an additive constant. In particular, the factor two in
Lemma~\ref{lem:space} is asymptotically tight, and six is the smallest
integer budget for which the current set size bounds the queue length.

\subsection{Average queue length with six inspections}\label{app:budget-average}

Lemma~\ref{lem:space} bounds the peak under arbitrary legal updates.
Here we bound the expected time-average at fixed set size. The initial queue
consists of exactly \(n\geq6\) live pluses. In each round, delete one element, run the six-inspection cleanup, and
insert one fresh replacement for the same owner. An adversary owns a
fraction \(f\) of the elements and may
choose its deletions using the current queue. On every honest turn the
deleted element is chosen uniformly among the \(H=(1-f)n\) honest live
elements, conditional on the history. Let \(p\) be the expected fraction
of adversarial turns in the first \(T\) rounds. Ownership and activity
are separate parameters.

\begin{theorem}\label{thm:average-load}
  Write \(\overline L=T^{-1}\sum_{t=1}^T L_t\), where \(L_t\) is the
  queue length after round \(t\). For every \(T\geq1\),
  \[
    \frac{\mathbb E[\overline L]}{n}
       \leq \frac32-\frac{(1-p)(1-f)}8 .
  \]
  In particular, uniformly random deletions give an expected time-average
  of at most \(11n/8\).\footnote{For \(10\%\) adversarial ownership and a
    \(10\%\) expected share of deletions, the bound is \(1.39875n<1.4n\).}
\end{theorem}
\begin{proof}
  A deletion makes two entries obsolete. If the queue has length \(L\)
  just before the deletion and the spent plus is at rank \(r\) from the
  head (starting at one), the entries have ranks \(r\) and \(L+1\).
  Exactly six entries are inspected every round. Before removal, the plus
  and minus respectively occupy
  \(\lfloor(r-1)/6\rfloor\) and \(\lfloor L/6\rfloor\) end-of-round
  samples, counting from this round. Until they are removed, both entries
  advance six places per round because every append goes behind them.

  An adversarial target has \(r-1\leq L\). On an honest turn the \(H\)
  eligible pluses occupy distinct ranks. Even the last \(H\) ranks have
  mean \(L-(H-1)/2\), so the conditional mean of \(r-1\) is at most
  \(L-H/2\). Summing the two lifetimes over all deletions counts the total
  obsolete occupancy. Lifetimes extending past round \(T\) only increase
  this upper bound. Thus
  \[
    T(\mathbb E[\overline L]-n)
       \leq \frac13\sum_{t=0}^{T-1}\mathbb E[L_t]
              -\frac{(1-p)TH}{12}.
  \]
  Since \(L_0=n\leq L_T\), the sum on the right is at most
  \(T\mathbb E[\overline L]\). Rearranging proves the claim.
\end{proof}

\end{document}